\documentclass[11pt]{article}
\usepackage[letterpaper,margin=1in]{geometry}
\usepackage[T1]{fontenc}
\usepackage[utf8]{inputenc}
\usepackage{times}
\usepackage{microtype}
\usepackage{parskip}
\usepackage{setspace}
\usepackage{titlesec}
\usepackage{graphicx}
\usepackage[font=footnotesize,labelfont=bf,skip=2pt,hypcap=false]{caption}
\usepackage{xcolor}
\usepackage[colorlinks=true,urlcolor=black,citecolor=black,linkcolor=black]{hyperref}
\usepackage{ragged2e}

\titleformat{\section}[runin]{\normalsize\bfseries}{}{0em}{}
\titlespacing*{\section}{0pt}{2pt}{5pt}

\newcommand{\ecicite}[2]{\hyperlink{bib-#1}{[#2]}}
\newcommand{\eciref}[4]{\hypertarget{bib-#1}{[#2]}\,\href{#3}{#4}\hspace{0.55em}}

\begin{document}

\begin{center}
{\fontsize{15}{18}\selectfont\bfseries
Energy-Efficient Generative AI Inference Through Hybrid Stochastic Computing and Monolithic 3D Near-Memory Co-Design\par}
{\small\textbf{Themes:} (1) The Next Frontier for Energy and Computing Performance; 
(2) Novel Architectures and Co-Design}\\
Bipin Thapa Magar$^{1}$, Ishan Thakkar$^{1}$, and Sudeep Pasricha$^{2}$\\
$^{1}$University of Kentucky, Lexington, KY, USA;
$^{2}$Colorado State University, Fort Collins, CO, USA\\
\textbf{Corresponding Author:} Ishan Thakkar; \textbf{E-mail:} \href{mailto:igthakkar@uky.edu}{igthakkar@uky.edu}
\end{center}

\vspace{3pt}
\section{Motivation.}
Generative AI inference spends much of its energy moving model parameters and activations between memory and compute~\ecicite{mutlu}{1}. Unlike LLMs and diffusion models, normalizing flows (NFs) combine exact likelihoods with single-pass sampling, suiting density estimation and scientific inference~\ecicite{zhai}{2}. They are also the hardest case for hardware: LLMs reuse weights across tokens and diffusion models reuse one network across denoising steps, but each NF stage has its own parameters, leaving conventional accelerators underutilized~\ecicite{m3dflow}{5}. Processing-near-memory (PNM) cuts this data movement by placing compute beneath stacked DRAM, but logic-die heat then raises memory temperatures and threatens reliable operation~\ecicite{hsu}{3},\ecicite{path}{4}. Energy-efficient NF acceleration must therefore cut data-movement energy without overheating the DRAM or sacrificing accuracy.

\section{Energy-Driven Co-Design.}
\begin{figure}[!ht]
\centering
\includegraphics[width=0.92\linewidth]{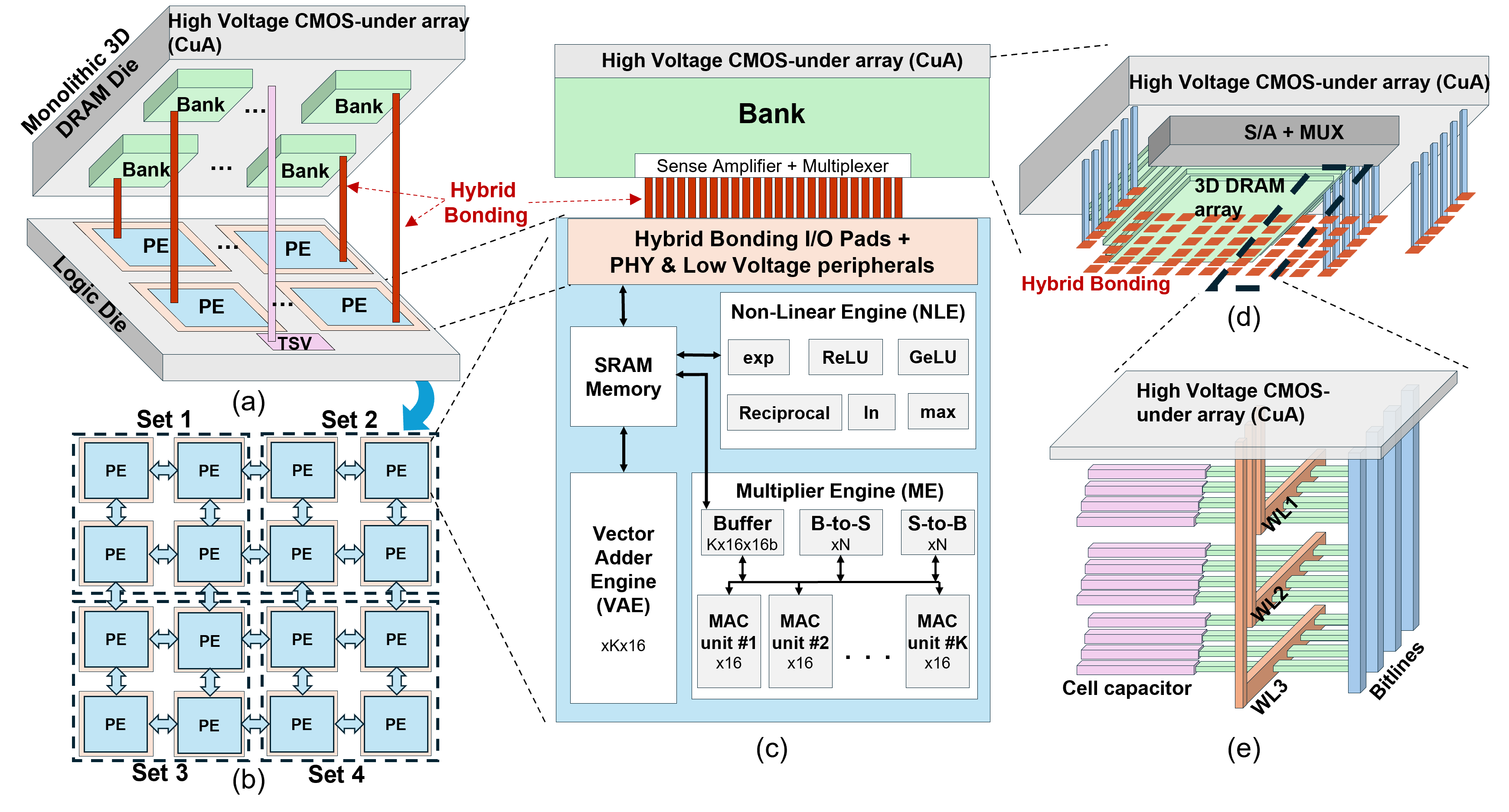}
\caption{M3D-FLOW architecture: (a) hybrid-bonded monolithic 3D DRAM (M3D) and logic die with bank-coupled processing elements (PEs); (b) example logic die with 16 PEs divided into four sets of 4 PEs each; (c) M3D-FLOW PE architecture with SRAM, vector adder, nonlinear, and multiplier engines, connected to an M3D bank; (d) M3D DRAM bank with sense amplifiers, multiplexers, and hybrid-bonding pads; (e) structure of M3D DRAM array with vertically stacked horizontal 1T1C cells.}
\label{fig:architecture}
\end{figure}

We present M3D-FLOW~\ecicite{m3dflow}{5}, a PNM architecture co-designed to resolve this tension (Fig.~\ref{fig:architecture}). To cut data movement, it hybrid-bonds a monolithic 3D-stackable (M3D) DRAM die to a logic die through 1-$\mu$m-pitch Cu--Cu pads, pairing every DRAM bank with a dedicated processing engine (PE) that contains multiplier, vector-adder, and nonlinear engines plus local SRAM. The DRAM's 1,024 stacked layers form eight latency tiers that together supply a modeled 2.38--3.79~TB/s, depending on the accessed tier. To keep the stack cool, M3D-FLOW uses hybrid binary--stochastic bfloat16 arithmetic (Fig.~\ref{fig:multiplier}): mantissas are multiplied through parallel bitwise AND operations~\ecicite{vatsavai}{6}, while exponents and additions remain binary. The synthesized stochastic mantissa multiplier needs 13$\times$ less area and 46$\times$ less power than its binary counterpart, so more multiply-accumulate (MAC) units fit within the same power and thermal budget. To keep that compute busy, tier-aware weight placement~\ecicite{stratum}{7} maps frequently accessed parameters to faster tiers, and SRAM double-buffering hides DRAM latency behind computation. Finally, spatial pipelining exploits the stage-by-stage structure of NFs: PEs are grouped into software-defined sets, each holding one flow stage's parameters, so successive inputs stream through all stages concurrently once the pipeline fills, raising utilization without extra hardware.

\section{Energy and Thermal Evaluation.}
We evaluate M3D-FLOW using 7-nm logic synthesis, cycle-accurate architectural simulation, and full-stack thermal modeling with HotSpot~\ecicite{hotspot}{9}. The performance and energy evaluation covers five NF workloads on CIFAR-10 and ImageNet32 at batch size 128. As shown in Fig.~\ref{fig:energy}, M3D-FLOW achieves average inference energy reductions of 76$\times$, 14$\times$, 5$\times$, and 3$\times$ compared with NVIDIA A100 GPU, TPUv7, Stratum~\ecicite{stratum}{7}, and NeuPIMs~\ecicite{neupims}{8}, respectively. Despite integrating 96K parallel MAC units, M3D-FLOW has a peak modeled logic-die power of 38~W, with the DRAM consuming 13~W at peak bandwidth. Under a 45$^\circ$C ambient temperature and the specified vapor-chamber cooling model, its peak simulated DRAM temperature is 58.3$^\circ$C, compared with 62.9$^\circ$C for PNM-DDR and 75.9$^\circ$C for Stratum, as shown in Fig.~\ref{fig:thermal}(a)--(c). This remains below the 85$^\circ$C safe operating limit. At the model level, stochastic computing incurs only a 2.2\% average increase in bits per dimension (BPD) relative to conventional bfloat16. Increasing stochastic bitstream length from 256 to 2,048 bits reduces multiplication mean absolute error from 0.19\% to 0.02\%, but increases execution time by 3.3$\times$ due to reduced converter parallelism. This highlights the trade-off between arithmetic accuracy and latency.

\section{Implications.}
M3D-FLOW demonstrates how low-power arithmetic, high-bandwidth memory integration, and workload-aware execution can jointly reduce the energy cost of generative AI inference. By improving compute density and reducing memory-access overhead while maintaining a safe modeled thermal envelope, the architecture provides a promising direction for energy-efficient 3D-integrated AI accelerators.

\clearpage

\vspace{-5pt}
\noindent
\begin{minipage}[t]{0.22\linewidth}
  \vspace{0pt}
  \centering
  \includegraphics[width=\linewidth]{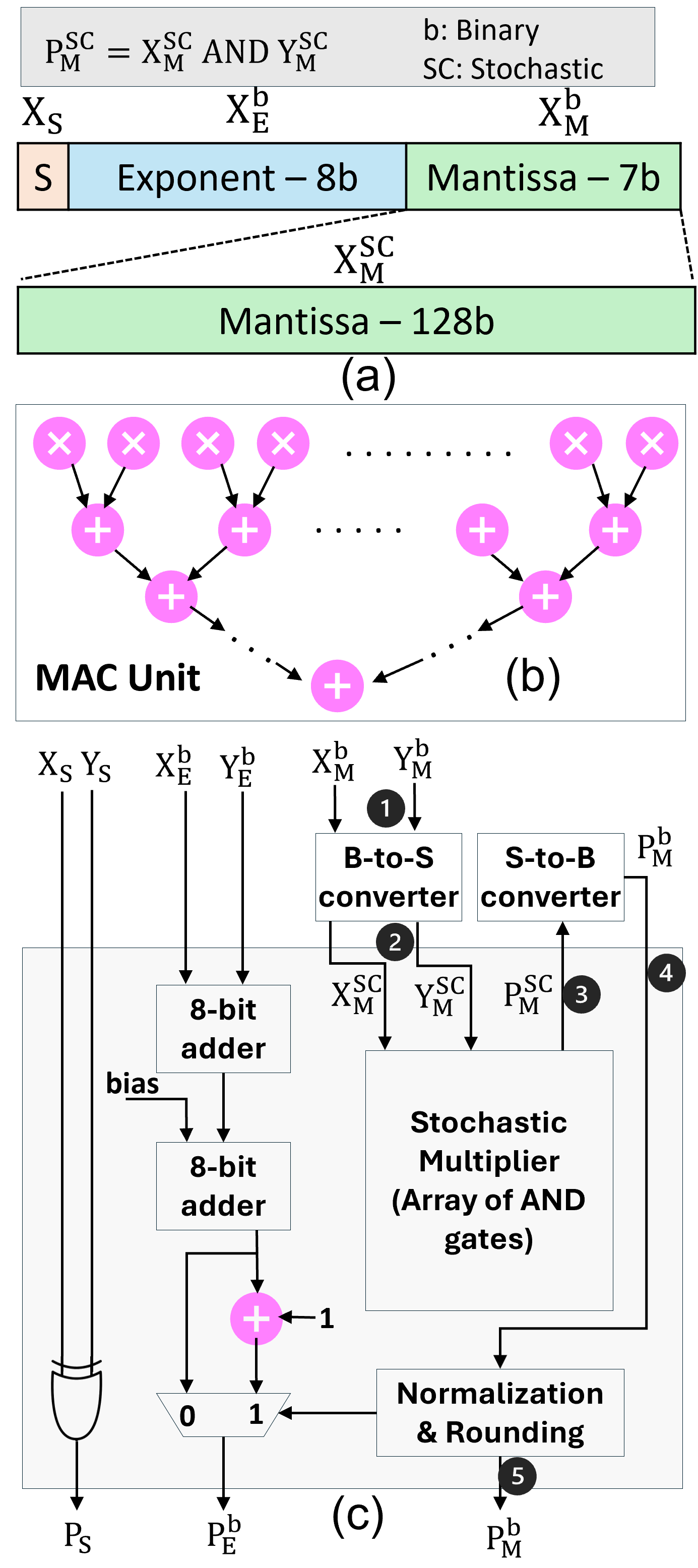}
  \captionof{figure}{Hybrid arithmetic: (a) bfloat16 (top) and stochastic (bottom) representations; (b) parallel MAC operations reduced through an adder tree; (c) multiplier datapath with binary-to-stochastic conversion, AND-based multiplication, stochastic-to-binary conversion, exponent addition, and normalization.}
  \label{fig:multiplier}
\end{minipage}
\hfill
\begin{minipage}[t]{0.75\linewidth}
  \vspace{0pt}
  \centering
  \includegraphics[width=0.8\linewidth]{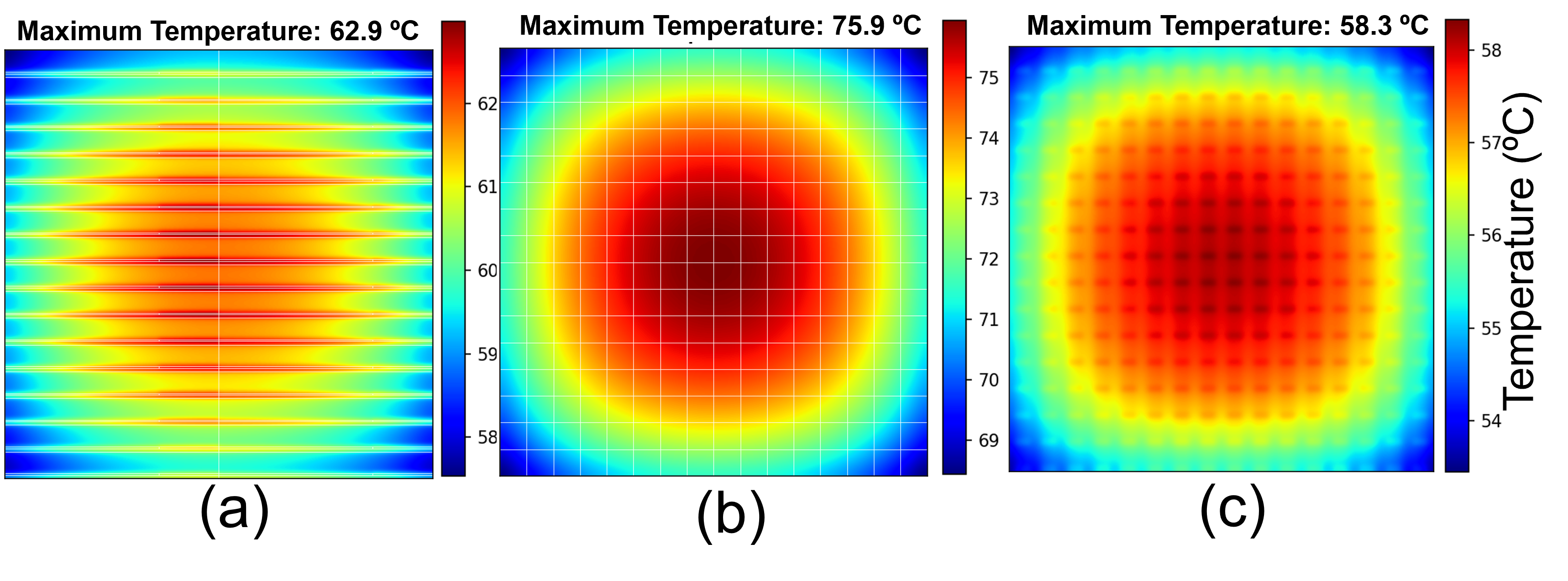}
  \captionof{figure}{Simulated DRAM thermal map comparison: (a) PNM-DDR, peak 62.9$^\circ$C; (b) Stratum, peak 75.9$^\circ$C; (c) M3D-FLOW, peak 58.3$^\circ$C. Color-bar ranges differ between panels.}
  \label{fig:thermal}
  \vspace{2pt}

  \includegraphics[width=0.8\linewidth]{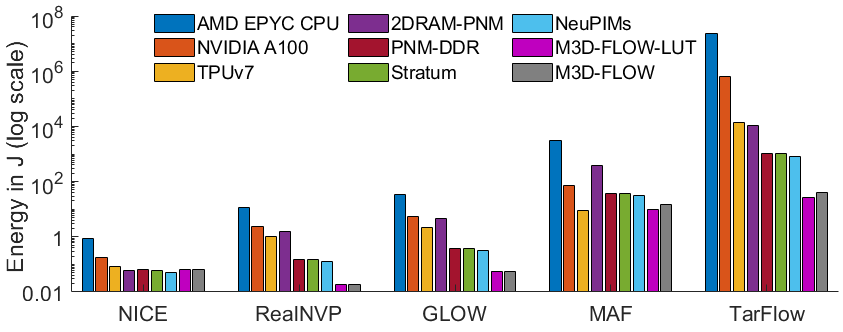}
  \captionof{figure}{Inference energy (J, logarithmic scale) for NICE, RealNVP, Glow, MAF, and TarFlow at batch size 128, compared across the evaluated accelerators.}
  \label{fig:energy}
\vspace{8pt}
\justifying
\noindent\textbf{References}\par\vspace{1pt}

{\footnotesize
\setstretch{0.85}
\setlength{\parskip}{0pt}
\noindent
\eciref{mutlu}{1}{https://link.springer.com/chapter/10.1007/978-981-16-7487-7_7}{O. Mutlu et al., A Modern Primer on Processing in Memory, Springer, 2022.}
\eciref{zhai}{2}{https://proceedings.mlr.press/v267/zhai25d.html}{S. Zhai et al., ICML, 2025.}
\eciref{hsu}{3}{https://doi.org/10.1109/MNANO.2025.3533815}{P.-K. Hsu et al., IEEE Nanotechnol. Mag., 2025.}
\eciref{path}{4}{https://doi.org/10.1145/3725843.3756087}{Z. Yue et al., MICRO, 2025.}
\eciref{m3dflow}{5}{https://arxiv.org/abs/2610.27371}{B. Thapa Magar et al., IEEE TCAD (accepted), 2026.}
\eciref{vatsavai}{6}{https://doi.org/10.1109/ISQED57927.2023.10129297}{S. S. Vatsavai and I. Thakkar, ISQED, 2023.}
\eciref{stratum}{7}{https://doi.org/10.1145/3725843.3756043}{Y. Pan et al., MICRO, 2025.}
\eciref{neupims}{8}{https://doi.org/10.1145/3620666.3651380}{G. Heo et al., ASPLOS, 2024.}
\eciref{hotspot}{9}{https://doi.org/10.1109/THERMINIC52472.2021.9626520}{J.-H. Han et al., THERMINIC, 2021.}
\par}
\end{minipage}
\end{document}